\documentclass[letterpaper,twocolumn,10pt]{article}
\usepackage[margin=0.72in,columnsep=0.28in]{geometry}
\usepackage{times}
\usepackage{amsmath,amssymb}
\usepackage{xspace}
\usepackage{xcolor}
\usepackage{booktabs}
\usepackage{graphicx}
\usepackage{hyperref}
\IfFileExists{enumitem.sty}{
  \usepackage{enumitem}
  \setlist{itemsep=1pt,topsep=2pt,parsep=0pt,partopsep=0pt}
}{}
\IfFileExists{cleveref.sty}{
  \usepackage{cleveref}
}{
  \newcommand{\cref}[1]{\autoref{#1}}
}

\hypersetup{
  colorlinks=true,
  linkcolor=blue!60!black,
  citecolor=blue!60!black,
  urlcolor=blue!60!black
}

\newcommand{\sys}{umt\xspace}

\begin{document}

\title{\Large \bf \sys: Allocation-Aware RDMA Transport and Zero-Staging\\
Characterization for Unified-Memory Accelerator SoCs}

\author{
{\rm Li Chen}\\
{\small Harnets.AI \;\textperiodcentered\; \texttt{chenli@harnets.ai}}\\
{\small Code: \url{https://github.com/li-ch/umt}}
}

\date{}

\maketitle

\begin{abstract}
Unified-memory accelerator systems place compute and I/O behind one
physical memory pool, yet network transports for distributed AI still
assume discrete-memory servers. Because every network transfer must
cross memory registration, the local memory bus, and the network
interface, we audit those assumptions along three axes on a
unified-memory testbed. First, allocation type replaces physical
location as the network accessibility boundary. Second, concurrent
transfers compete directly with compute for shared memory bandwidth and
capacity. Third, endpoint network engines cap throughput well below
link capacity. Guided by these three findings, we design and
open-source \sys (\url{https://github.com/li-ch/umt}), a lean userspace
RDMA transport operating under fixed resource budgets. \sys supports
framed collectives alongside one-sided cache transfers with explicit
GPU-ready completion. Because unified memory lets the GPU write
directly into network-registered allocations, \sys eliminates
intermediate staging copies and lifts end-to-end transfer throughput by
28\% over staged pipelining. In disaggregated LLM serving, \sys reduces
mean time to first token by 9.2\% over kernel TCP on the staged path.
Finally, our prototype placing the serving KV cache directly in
registered host memory confirms functional feasibility while exposing a
3.5 to 3.7\% decode latency penalty, highlighting an open systems
tradeoff between copy elimination and real attention latency.
\end{abstract}

\section{Introduction}
\label{sec:intro}

Accelerator systems are converging on unified memory across both
datacenter modules and desktop workstations. At datacenter scale,
NVIDIA Grace Hopper and GB200 connect CPU and GPU behind a coherent
link, while AMD MI300A unifies them on one HBM
stack~\cite{gh200,gb200,mi300a}. At workstation scale, GB10, Strix
Halo, and Apple M-series SoCs bring the same memory organization to
compact nodes~\cite{dgx-spark,amd-strix-halo,apple-m3-ultra}. Across
this hardware class, CPU cores, GPU compute engines, and I/O agents
draw on one physical memory system. Distributed LLM serving extends
these nodes over a network: prefill/decode (PD) disaggregation migrates
entire KV caches between instances, while collectives synchronize
replicated or sharded model
state~\cite{zhong2024distserve,patel2024splitwise,qin2024mooncake}.

Existing GPU network transports still assume discrete-memory servers.
NCCL, UCX, and KV-transfer engines reach GPU memory through GPUDirect
RDMA peer-memory modules and fall back to pinned host staging when
peer-memory is absent~\cite{nccl,ucx,qin2024mooncake,gpudirect}. Both
paths rely on three discrete-memory premises covering addressing,
bandwidth isolation, and memory capacity. First, they assume that
physical location determines NIC accessibility. Second, they assume
that staging copies cross a PCIe link isolated from GPU execution.
Third, they assume that staging buffers occupy host DRAM separate from
GPU memory capacity. On unified-memory SoCs, all three premises fail.
Allocation type replaces physical location as the NIC accessibility
boundary. Staging traffic competes directly with GPU execution on the
same memory controller. Endpoint DMA engines, rather than wire line
rate, become the binding throughput limit.

We audit these assumptions on one concrete instance of the class: a
back-to-back pair of NVIDIA DGX Spark nodes, each built around one GB10
SoC with 128~GB of unified LPDDR and a dual-200~GbE ConnectX-7 RoCE
NIC~\cite{dgx-spark,dgx-spark-porting}. We treat GB10 as a motivating
instance rather than a universal lower bound. Members of the class that
include an HBM tier or working \texttt{peermem} support can reverse
individual cost tradeoffs, so our portable contribution is the
measurement framework and endpoint design rather than instance-specific
thresholds.

Guided by our measurements, we build and open-source \sys
(\url{https://github.com/li-ch/umt}), a lean userspace RDMA transport
and C/CUDA microbenchmark suite that runs inside unprivileged
containers without kernel tuning. Because unprivileged deployment on
unified memory requires static resource bounds across both collective
and cache-transfer traffic, we structure \sys around three design
pillars. First, the core operates with fixed resource budgets and
exposes multi-engine protection domains over RoCE. Second, an external
plugin pairs a framed hybrid RDMA/TCP protocol with NCCL collectives to
eliminate receive-buffering deadlocks. Third, a one-sided KV interface
provides slab transfers with explicit GPU-ready completion flags. We
also evaluate the zero-staging path that unified memory enables: GPU
kernels write payloads directly into NIC-registered host allocations
over the coherent fabric, removing intermediate staging copies.

This technical report documents four contributions grounded strictly in
measured hardware artifacts:
\begin{itemize}
\item \textbf{Unified-memory transport audit (\cref{sec:char}).}
Tracing a GPU-state transfer from buffer allocation through bus
sharing, memory capacity, wire transmission, and final GPU consumption
exposes five broken discrete-era assumptions on GB10. First,
\texttt{ibv\_reg\_mr} fails with \texttt{EFAULT} on \texttt{cudaMalloc}
and \texttt{cudaMallocManaged}. Second, concurrent RDMA slows GPU
execution by 5.9 to 12.9\%. Third, staging slabs displace serving memory
one for one. Fourth, two RDMA engines cap single-client throughput at
22.22~GB/s against 50~GB/s of installed line rate. Fifth, GPU
consumption speed depends on allocation type.
\item \textbf{Open-source transport and plugin (\cref{sec:design}).}
We release the \sys C core with multi-engine protection-domain wiring.
On top of that core, we provide a framed hybrid NCCL plugin that
resolves lazy-\texttt{irecv} deadlocks alongside a one-sided KV
transfer and GPU-ready flag completion protocol.
\item \textbf{Microbenchmark and serving evaluation (\cref{sec:eval}).}
We evaluate \sys across one-sided transfers, collectives, zero-staging
pipelines, and disaggregated serving. One-sided writes sustain
11.40~GB/s on one engine, 20.14~GB/s across two engines on one cable
(95.0\% remote CPU idle), and 22.22~GB/s across two cables with zero
measurable interference against concurrent collectives. The framed NCCL
plugin reaches 10.65~GB/s on 1~GB \texttt{all\_reduce} (up from
2.10~GB/s unframed). Zero-staging direct production hits the 19.8~GB/s
wire floor (+28\% over best staged at 448~MiB), and staged PD
disaggregation over \sys cuts mean TTFT by 9.2\% against TCP.
\item \textbf{Early host-pool serving integration and open problems
(\cref{sec:open}).} We prototype placing the SGLang KV pool directly in
NIC-registered pinned host memory via a bit-exact Triton direct-store
kernel. Real serving exposes a +3.5 to +3.7\% decode latency penalty
that contradicts synthetic decode-order microbenchmarks, defining a
concrete open problem for future unified-memory serving runtimes.
\end{itemize}

\section{Unified-Memory Transport Audit on GB10}
\label{sec:char}

Unified-memory accelerator systems span datacenter modules and desktop
workstations, as summarized in \cref{tab:class}. Every member places
CPU, GPU, and I/O controllers behind a shared physical memory system.
Whether a discrete-memory transport survives on a given machine depends
on three hardware axes: available memory bandwidth, the coherence
interconnect between agents, and whether vendor drivers permit direct
NIC registration of device allocations. On our testbed, two NVIDIA DGX
Spark nodes connect back-to-back over 200~GbE RoCE v2 (ConnectX-7, link
MTU 1500, active RoCE MTU 1024) inside containers without root
privileges (\texttt{--device=/dev/infiniband --cap-add=IPC\_LOCK
--ulimit memlock=-1}).

\begin{table}[t]
\centering
\resizebox{\columnwidth}{!}{
\begin{tabular}{@{}lllll@{}}
\toprule
System & Memory (BW) & Agents' link & NIC attach & Device-mem RDMA \\
\midrule
GH200~\cite{gh200} & LPDDR+HBM (512 / 4900~GB/s) & NVLink-C2C 900~GB/s coh. & PCIe Gen5 & peermem (HBM); LPDDR undocumented \\
GB200~\cite{gb200} & LPDDR+HBM (512 / 16000~GB/s) & NVLink-C2C coh. & PCIe & peermem model \\
GB10~\cite{dgx-spark} & LPDDR only (273~GB/s) & coherent on-package & PCIe (CX-7) & unsupported~\cite{dgx-spark-porting} \\
MI300A~\cite{mi300a} & HBM only (5300~GB/s) & Infinity Fabric coh. & PCIe Gen5 & undocumented \\
M3 Ultra~\cite{apple-m3-ultra} & LPDDR (819~GB/s) & UMA & TB5 & none \\
Strix Halo~\cite{amd-strix-halo} & LPDDR (256~GB/s) & UMA & none & none \\
\bottomrule
\end{tabular}}
\caption{Unified-memory accelerator systems. Each member unifies CPU,
GPU, and I/O behind one physical memory system, while differing in
memory tier and device-memory RDMA support.}
\label{tab:class}
\end{table}

\subsection{Serving Topology: Why KV Movement Dominates}
\label{sec:char-topo}

Before optimizing any transport path, we measure which distributed
serving topology actually pays off on two GB10 nodes running SGLang
v0.5.19 with Qwen2.5-7B~\cite{zheng2024sglang,qwen2025qwen25}. Because
a 7B model fits comfortably inside one node's 128~GB LPDDR, two-node
tensor parallelism (TP2) loses to a single-node TP1 server on every
tested workload class (1.268 vs.\ 1.527~req/s). Running two independent
TP1 replicas yields 2.808~req/s, a 121.5\% throughput gain over TP2.
Consequently, the inter-node traffic that matters most on small
unified-memory clusters is whole-context KV migration for PD
disaggregation and prefix sharing, rather than all-reduce-heavy gang
tensor parallelism.

\subsection{Five Broken Discrete-Memory Assumptions}
\label{sec:char-breaks}

To evaluate the full lifecycle of a GPU-state transfer from buffer
creation to remote consumption, we audit five discrete-memory
assumptions using our open-source microbenchmarks
(\texttt{alloc\_matrix.cu}, \texttt{rw\_pingpong.c}, and
\texttt{kv\_bench.c}). These five checks cover memory registration,
shared-bus contention, staging capacity, NIC engine service rate, and
destination consumption visibility.

\begin{table}[t]
\centering
\resizebox{\columnwidth}{!}{
\begin{tabular}{@{}llllll@{}}
\toprule
Allocation path & GPU access & CPU access & NIC registration &
Required handoff & Observed performance \\
\midrule
Ordinary CUDA device (\texttt{cudaMalloc}) & yes & no coherent access &
no conventional path & staged copy via host memory &
219.1~GB/s GPU; host stage 12.8/59.3~GB/s; reg.\ fails (EFAULT) \\
Managed (\texttt{cudaMallocManaged}) & yes & yes &
no (EFAULT, both engines)
& staged copy via host memory
& 164.9~GB/s GPU; 27.3~GB/s CPU \\
Pinned host (\texttt{cudaHostAlloc}) & yes, over the coherent link & yes &
yes & none on the NIC leg &
205.2~GB/s GPU; 24.6~GB/s CPU; 20.6~GB/s NIC write \\
Registered host slab (\sys pool) & yes, over the coherent link & yes & yes
& none &
165.4~GB/s GPU; 23.8~GB/s CPU; 19.2~GB/s NIC write; concurrent
GPU+NIC verified \\
\bottomrule
\end{tabular}}
\caption{Memory accessibility matrix on GB10 (\texttt{alloc\_matrix.cu},
512~MiB per mode: GPU copy kernel, CPU \texttt{memcpy}, striped
dual-engine RDMA write, and concurrent GPU+NIC overlap).}
\label{tab:access}
\end{table}

\noindent\textbf{Break 1: Allocation type replaces physical location as
the NIC boundary.}
Physical memory unification does not make ordinary CUDA allocations
NIC-accessible. \cref{tab:access} shows that \texttt{ibv\_reg\_mr}
fails with \texttt{EFAULT} (errno 14) on both RDMA engines for both
\texttt{cudaMalloc} and \texttt{cudaMallocManaged} buffers because
GB10 lacks GPUDirect RDMA peer-memory support~\cite{dgx-spark-porting}.
Only host-typed allocations (\texttt{cudaHostAlloc} and standard
\texttt{malloc} registered with \texttt{cudaHostRegister}) succeed in
\texttt{ibv\_reg\_mr} across both engines. Crucially, the GPU reads and
writes these registered host allocations directly over the coherent
on-package fabric at 165.4~GB/s (\texttt{hostreg}) to 205.2~GB/s
(pinned host), compared to 219.1~GB/s for \texttt{cudaMalloc}.
Furthermore, concurrent GPU kernel execution and RDMA WRITE on disjoint
halves of one registered buffer complete byte-exact over 2.6~s (1,109
kernel iterations and 8 NIC passes).

\noindent\textbf{Break 2: Transfer traffic slows concurrent GPU execution.}
On discrete servers, host-side staging copies and RDMA DMA touch host
DRAM while GPU kernels run against HBM. On GB10, all three share a
273~GB/s LPDDR subsystem. Running a bandwidth-bound GPU kernel
concurrently with dual-engine RDMA transfers slows GPU execution by
5.9 to 7.9\% under RDMA WRITE and by 12.9\% under RDMA READ pull.
Write-direction interference is modest, whereas read-pull traffic
imposes a measurable execution tax that transport policies cannot
ignore.

\noindent\textbf{Break 3: Staging slabs displace serving capacity one
for one.}
Because host DRAM and GPU memory are the same 128~GB pool, allocating
multi-gigabyte pinned staging arenas directly shrinks the memory
available for model weights and KV caches. For a 7B model serving 8K
contexts ($\sim$448~MiB per context in Qwen2.5-7B GQA), maintaining
redundant device pools and pinned staging slabs wastes unified capacity
and adds copy latency.

\noindent\textbf{Break 4: Endpoint DMA engines, not wire line rate, cap
throughput.}
Each DGX Spark exposes two live RDMA functions (\texttt{rocep1s0f0} and
\texttt{roceP2p1s0f0}) behind one 200~GbE OSFP cable (25~GB/s nominal
line rate per link, 50~GB/s across both cages). Hardware counter
audits (\texttt{tx\_vport\_rdma\_unicast} vs.\ chip-shared
\texttt{tx\_bytes\_phy}) reveal that a single RDMA engine saturates at
11.8 to 12.2~GB/s regardless of MTU or queue-pair count. Striping
across both engines lifts single-cable throughput to 20.14~GB/s (50/50
wire split) and two-cable throughput (one engine per cable) to
22.22~GB/s. Meanwhile, event-driven completion queues incur a
$\sim$1~ms kernel wake-up wall (892 to 1,056~$\mu$s median RTT vs.\
3.87~$\mu$s busy-poll), making a dedicated busy-poll progress core
mandatory for low latency.

\noindent\textbf{Break 5: DMA completion is not GPU readiness.}
RDMA WRITE completion guarantees only that bytes landed in the remote
registered host buffer. On a unified-memory endpoint, the consuming
GPU still requires a defined visibility and ordering boundary across
striped queue pairs. Moreover, its consumption throughput depends on
whether it reads directly from the registered slab or pays for a
scatter copy into device memory.

\subsection{Dead Paths in Existing Stacks}
\label{sec:char-dead}

Our baseline audit also mapped stack failures that \sys avoids by
design. Native InfiniBand inside the serving container's NCCL 2.30.7
exhibits nondeterministic incomplete QP connects, and mounting the
HPCX plugin under NCCL 2.30.7 hits ABI instability. Enabling
\texttt{NCCL\_PROTO=LL128} over sockets hangs microbenchmarks at
initialization and degrades serving tail latency. Enabling SHARP or
\texttt{COLLNET} hangs because no switch offload daemon exists on a
back-to-back link.

\section{Architecture and Implementation}
\label{sec:design}

\begin{figure}[t]
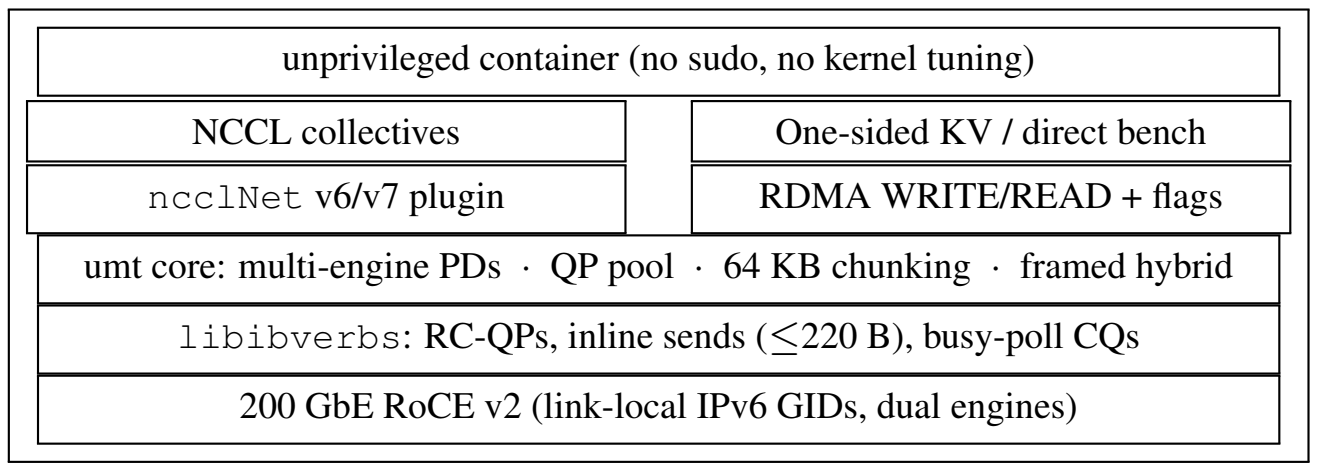

\centering
\resizebox{\columnwidth}{!}{%
\fbox{\scriptsize
\begin{tabular}{@{}c@{}}
\fbox{\parbox{0.92\columnwidth}{\centering unprivileged container (no sudo, no kernel tuning)}}\\[3pt]
\begin{tabular}{@{}cc@{}}
\fbox{\parbox{0.43\columnwidth}{\centering NCCL collectives}} & \fbox{\parbox{0.43\columnwidth}{\centering One-sided KV / direct bench}}\\[2pt]
\fbox{\parbox{0.43\columnwidth}{\centering \texttt{ncclNet} v6/v7 plugin}} & \fbox{\parbox{0.43\columnwidth}{\centering RDMA WRITE/READ + flags}}\\
\end{tabular}\\[3pt]
\fbox{\parbox{0.92\columnwidth}{\centering \sys core: multi-engine PDs \;\textperiodcentered\; QP pool \;\textperiodcentered\; 64~KB chunking \;\textperiodcentered\; framed hybrid}}\\[2pt]
\fbox{\parbox{0.92\columnwidth}{\centering \texttt{libibverbs}: RC-QPs, inline sends ($\le$220~B), busy-poll CQs}}\\[2pt]
\fbox{\parbox{0.92\columnwidth}{\centering 200~GbE RoCE v2 (link-local IPv6 GIDs, dual engines)}}\\
\end{tabular}}}
\caption{Architecture of \sys. One C core serves both the NCCL external
network plugin and the one-sided KV transfer path.}
\label{fig:arch}
\end{figure}

We design \sys as a lean userspace RDMA transport organized around one
C core (\texttt{src/umt\_core.c}, \texttt{src/umt.h}) and two consumer
facades: an NCCL external network plugin (\texttt{src/net\_plugin.c})
and a one-sided KV transfer interface (\cref{fig:arch}). Everything
compiles and runs inside unprivileged containers with \texttt{libibverbs}
and zero kernel modifications.

\subsection{Core Transport and Multi-Engine Wiring}
\label{sec:design-core}

The \sys core establishes reliable-connection (RC) queue pairs over a
non-blocking TCP side channel, eliminating any dependency on
\texttt{rdma\_cm}. During connection setup, each endpoint exchanges
the queue-pair metadata required to walk its QP through \texttt{INIT},
\texttt{RTR}, and \texttt{RTS} (QP number, packet sequence number,
remote key, virtual address, and link-local IPv6 GID). To keep both
small-message latency low and large-message throughput saturated, we
apply two complementary groups of verbs optimizations~\cite{rdma-perf}.
On the latency path, the core uses inline sends up to 220~B and
busy-poll completion queues with a bounded yield budget. On the
bandwidth path, it applies 64~KB scatter-gather chunking and selective
signaling with a 64-WR outstanding budget.

Because GB10's two RDMA engines (\texttt{rocep1s0f0} and
\texttt{roceP2p1s0f0}) are distinct verbs devices, protection domains
and memory keys do not cross engines. \sys parses a wiring specification
from \texttt{UMT\_PORTS} (\texttt{dev:port:gid:iface;...}) and
allocates one protection domain per engine. To let callers stripe one
virtual buffer across engines with independent keys, the API exposes
engine-selecting registration (\texttt{umt\_reg\_mr\_on},
\texttt{umt\_reg\_mr\_ep}) alongside engine-selecting connection
primitives (\texttt{umt\_listen\_p}, \texttt{umt\_connect\_p}).

\subsection{NCCL Plugin Facade and Framed Hybrid Protocol}
\label{sec:design-nccl}

The plugin facade (\texttt{src/net\_plugin.c}, \texttt{src/nccl\_abi.h})
implements \texttt{ncclNet} v6 and v7 (\texttt{libnccl-net.so}, tested
against NCCL 2.27.7). Early unframed RC-QP integration passed small and
large collectives only under \texttt{NCCL\_PROTO=LL} (2.10~GB/s at
1~GB) and deadlocked under \texttt{NCCL\_PROTO=SIMPLE}. Root-cause
tracing revealed a message-pairing contract mismatch: NCCL's
\texttt{SIMPLE} protocol issues \texttt{isend} before the peer posts a
matching \texttt{irecv}, assuming socket-like receive buffering that
raw RC-QP \texttt{SEND}/\texttt{RECV} lacks.

We resolve this mismatch with a framed hybrid protocol
(\texttt{UMT\_FRAME=1}). Every message begins with a 16-byte header
carried over the RC-QP into a pre-posted receive ring that emulates a
socket buffer, removing the lazy-\texttt{irecv} deadlock. Payloads at
or below \texttt{UMT\_HYBRID\_THRESH} ride inline inside the RDMA
frame, while larger payloads can optionally ride parallel TCP streams
(\texttt{UMT\_STREAMS}) ordered behind the RDMA notice. In frame-inline
mode, all payload bytes stay on RDMA and pass byte-exact collectives
from 8~B to 1~GB without restricting NCCL to \texttt{LL}.

\subsection{One-Sided KV Transfer and GPU-Ready Completion}
\label{sec:design-kv}

For KV cache migration, \sys exposes one-sided RDMA WRITE push and READ
pull over pre-registered host slabs so the remote CPU never touches
payload bytes. To establish a GPU-ready completion boundary without
requiring per-chunk interrupts, the receiver appends a 64-byte flag
region (\texttt{UMT\_KV\_FLAG\_BYTES}) to the exported slab.

Ordering on one RC-QP guarantees that a small RDMA WRITE carrying a
monotonically increasing sequence number (\texttt{umt\_kv\_flag\_post})
becomes visible only after all prior payload WRITEs on that same QP
land. When a transfer stripes payload chunks across multiple QPs or
multiple engines, per-QP ordering does not span QPs. \sys therefore
reaps all payload send completions across every participating QP before
posting the completion flag on a designated QP. The destination polls
\texttt{umt\_kv\_flag\_done} to observe completion without host
interrupts.

\subsection{Zero-Staging Direct Production}
\label{sec:design-direct}

Because GB10 allows GPU kernels to write directly into NIC-registered
host memory over the coherent fabric (\cref{tab:access}), \sys
supports a zero-staging produce-to-arrive pipeline evaluated in
\texttt{bench/e2e\_direct.cu}. Instead of writing KV tensors into
\texttt{cudaMalloc} device memory and copying them through a D2H
staging arena, the GPU producer writes chunks directly into the
NIC-registered slab and updates a per-chunk host-visible readiness
flag. A dedicated CPU progress thread polls these flags and immediately
posts dual-engine RDMA WRITEs for each ready chunk, overlapping GPU
production with wire transmission and eliminating the intermediate copy
entirely.

\subsection{Fixed Resource Budgets and Scope}
\label{sec:design-scope}

\sys enforces fixed, statically configured limits on queue-pair depth
(\texttt{UMT\_QP\_MAX\_WR}), completion-queue size (\texttt{UMT\_CQ\_SIZE}),
chunk size (64~KB), and hybrid thresholds. We do not implement a
dynamic pressure-aware admission controller in this release. We also
deliberately omit three classes of acceleration based on our platform
audit. First, we exclude UD/multicast and SHARP switch offload because
back-to-back links lack switch daemons and hang on \texttt{COLLNET}.
Second, we omit kernel MTU and congestion tuning because unprivileged
containers cannot alter host kernel state. Third, we omit GPUDirect
peer-memory integration because GB10 rejects device-memory
registration.

\section{Evaluation}
\label{sec:eval}

We evaluate \sys on two back-to-back NVIDIA DGX Spark (GB10, 128~GB
unified LPDDR, ConnectX-7 dual-200~GbE RoCE) nodes. Every microbenchmark
point runs at least 1,000 repetitions or multiple pattern-fenced passes
with byte-exact verification outside the timed window. Keeping
verification outside the timed window proved essential: our early runs
suffered an apparent throughput cap caused by in-window verification
loops until hardware wire counters exposed the artifact. Because our
measurements span different engine counts, copy paths, and metrics
(payload GB/s vs.\ NCCL \texttt{busbw}), \cref{tab:domains} records the
exact resource domain for every bandwidth number we report.

\begin{table}[t]
\centering
\resizebox{\columnwidth}{!}{
\begin{tabular}{lllll}
\toprule
Path & Resources used & Copy path & Metric meaning & Result \\
\midrule
Raw WRITE, 1 engine & 1 QP, 1 of 2 engines, 1 cable & host-bounce
registration; receiver adds no copy & receiver-usable payload GB/s on the
1.9~GB image & 11.37 to 11.40 \\
Raw WRITE, 2 engines & 1 QP per engine & per-engine registration &
receiver-usable payload GB/s on the 1.9~GB image & 20.14; 19.99, 20.26
replication \\
Raw WRITE, 2 engines & 1 QP per engine & per-engine registration &
receiver-usable payload GB/s on the 256~MB image & 17.58 \\
\sys plugin, NCCL LL & 1 engine & LL flag framing plus proxy-thread copies
& NCCL busbw, 1~GB \texttt{all\_reduce} & 2.10 \\
\sys plugin, frame-inline & 1 engine & arena and receive-ring bounce on
NCCL's proxy thread & NCCL busbw, 1~GB \texttt{all\_reduce} & 10.65 \\
\sys plugin, frame-inline & both engines, exact 50/50 split & same bounce
copies, one proxy thread & NCCL busbw, 1~GB \texttt{all\_reduce} & no
gain: 109.8 vs 106.7~ms paired \\
\sys plugin, frame TCP & 4 worker-fed TCP sockets & kernel stack, striped
block records & NCCL busbw, 1~GB \texttt{all\_reduce} & 6.02 \\
NCCL internal IB & 1 engine & pre-registered buffers, no extra copy &
NCCL busbw, 1~GB \texttt{all\_reduce} & 11.56 (92.9~ms) \\
NCCL internal IB & both engines & pre-registered buffers & NCCL busbw,
1~GB \texttt{all\_reduce} & 18.66 (57.6~ms) \\
True kernel sockets & CPU only, IB disabled & kernel stack both ends &
NCCL busbw, 1~GB \texttt{all\_reduce} & 1.92 to 2.0 default; 9.85 plateau \\
TCP single stream & CPU only & kernel stack & payload GB/s, KV bench &
1.18 to 1.35 \\
\bottomrule
\end{tabular}}
\caption{Resource-domain record for all reported bandwidth figures.
Rows differ in active RDMA engines, copy path, and metric definition.}
\label{tab:domains}
\end{table}

\subsection{Transport Floor: Latency and Bandwidth}
\label{sec:eval-physics}

\cref{tab:latency} and \cref{tab:bw} report the raw RC-QP verbs floor
against kernel TCP measured with \texttt{bench/rw\_pingpong.c}.
Busy-poll verbs achieves 3.87~$\mu$s median RTT (4.42~$\mu$s p99) at
8~B, compared to 775~$\mu$s for kernel TCP (200$\times$ lower). Event-driven
verbs completions collapse to 892 to 1,056~$\mu$s median RTT across all
small sizes because interrupt wake-ups dominate the path. On the
bandwidth axis, a single RDMA engine saturates at 11.79 to 11.81~GB/s
from 64~KB to 1~GB across both WRITE and send/recv, outperforming
single-stream TCP (0.82 to 1.12~GB/s) by over 10$\times$.

\begin{table}[t]
\centering
\resizebox{\columnwidth}{!}{
\begin{tabular}{lrrrrrr}
\toprule
 & \multicolumn{2}{c}{verbs busy} & \multicolumn{2}{c}{verbs event} &
 \multicolumn{2}{c}{TCP} \\
Size & p50 & p99 & p50 & p99 & p50 & p99 \\
\midrule
8~B   & 3.87  & 4.42  & 892  & 2109 & 775 & 1807 \\
64~B  & 5.42  & 5.87  & 1036 & 2144 & 603 & 1578 \\
512~B & 6.61  & 7.10  & 1056 & 2154 & 617 & 1613 \\
4~KB  & 12.56 & 13.07 & 1038 & 2141 & 645 & 1241 \\
64~KB & 24.34 & 25.23 & 1046 & 2143 & 818 & 1410 \\
\bottomrule
\end{tabular}}
\caption{Round-trip latency in $\mu$s (median and p99, 1,000
repetitions) for RC-QP verbs under busy and event polling versus kernel
TCP in the same container pair.}
\label{tab:latency}
\end{table}

\begin{table}[t]
\centering
\resizebox{\columnwidth}{!}{
\begin{tabular}{lrrrr}
\toprule
Size & WRITE busy & WRITE event & send/recv busy & TCP \\
\midrule
4~KB   & 11.40 & 9.73  & 8.84  & 0.479 \\
64~KB  & 11.80 & 10.07 & 9.94  & 0.647 \\
1~MB   & 11.81 & 11.89 & 10.26 & 1.12 \\
16~MB  & 11.81 & 11.81 & 11.66 & 0.91 \\
64~MB  & 11.81 & 11.81 & 11.81 & 0.89 \\
256~MB & 11.79 & 11.79 & 11.79 & 0.82 \\
1~GB   & 11.79 & 11.79 & 11.79 & 0.85 \\
\bottomrule
\end{tabular}}
\caption{Single-engine bandwidth in GB/s ($10^9$~B/s), 1,000
repetitions per point, depth 64 for verbs versus single-stream TCP.}
\label{tab:bw}
\end{table}

\subsection{One-Sided KV Transfer and Plane Isolation}
\label{sec:eval-kv}

\cref{tab:kv} evaluates one-sided KV slab transfers using
\texttt{bench/kv\_bench.c} on a 1.9~GB synthetic stress image (4$\times$
one 448~MiB Qwen2.5-7B 8K-token context) and a 256~MB image. A single
RDMA engine sustains 11.37~GB/s regardless of whether 1, 2, or 4 QPs
are active. Striping across both RDMA engines lifts single-cable
throughput by 1.77$\times$ to 20.14~GB/s (replicated at 19.99 and
20.26~GB/s) with an exact 50/50 split on per-engine RDMA counters and
95.0\% remote CPU idle. Adding a second cable (one engine per cable)
reaches 22.22~GB/s, while dual-engine READ pull reaches 15.36~GB/s.

\begin{table}[t]
\centering
\resizebox{\columnwidth}{!}{
\begin{tabular}{lrrl}
\toprule
Mode & GB/s & Remote idle & Verdict \\
\midrule
WRITE push, 1 QP, 256~MB         & 10.80 & 94.6\% & pattern-fenced \\
WRITE push, 1 QP, 1.9~GB         & 11.37 & 95.1\% & pattern-fenced \\
WRITE push, 2 engines, 256~MB    & 17.58 & 94.8\% & pattern-fenced \\
WRITE push, 2 engines, 1.9~GB    & 20.14 & 95.0\% & pattern-fenced, 50/50 wire \\
WRITE push, 2 engines/2 cables   & 22.22 & n/m & pattern-fenced, one engine per cable \\
READ pull, 2 engines, 1.9~GB     & 15.36 & 95.0\% & byte-exact, full scan \\
WRITE push, 2 QPs                & 11.41 & 95.1\% & pattern-fenced \\
WRITE push, 4 QPs                & 11.30 & 95.2\% & pattern-fenced \\
READ pull, 256~MB to 1.9~GB      & 8.28 to 8.94 & 95.0\% & byte-exact, full scan \\
Concurrent ingress, 4 flows      & 14.67 agg. & 80.0\% & fairness 1.21 \\
TCP single stream                & 1.18 to 1.35 & n/a & ratio baseline \\
\bottomrule
\end{tabular}}
\caption{One-sided KV transfer results (\texttt{kv\_bench.c}). Remote
CPU idle is sampled from \texttt{/proc/stat} across the transfer
window.}
\label{tab:kv}
\end{table}

Enabling the remote completion flag mailbox on the dual-engine path
holds transfer throughput at 19.97~GB/s with a median notification
latency of 2,118~$\mu$s (2,143~$\mu$s p99, 2,734~$\mu$s max), adding
about 2\% overhead on a 94~ms 1.9~GB transfer. To test cross-plane
interference, we run a 256~MiB NCCL \texttt{all\_reduce} through the
\sys plugin concurrently with dual-engine KV push: collective median
latency shifts from 27.49~ms isolated to 27.98~ms concurrent (+1.8\%,
minimum latency unchanged at 26.65 vs.\ 26.72~ms) while KV push
sustains 21.30~GB/s. RC per-QP isolation allows both planes to share
both engines without measurable degradation. Under four-client
concurrent ingress into one receiving engine, aggregate throughput
reaches 14.67~GB/s with 1.21 max/min fairness, while splitting 2+2
senders across two cables reaches 33.13~GB/s aggregate ingress.

\subsection{Zero-Staging Direct Production}
\label{sec:eval-race}

\cref{tab:race} compares staged D2H+RDMA pipelines against direct GPU
production into NIC-registered host slabs using
\texttt{bench/e2e\_direct.cu} (mean of three pattern-fenced runs).
At 448~MiB, direct pipelined production reaches 17.1~GB/s against
13.3~GB/s for the best staged pipeline (+28\% from eliminating staging,
while pipelining alone adds 2.4\% over direct serial at 16.7~GB/s). At
1.9~GB, direct pipelined production reaches 19.8~GB/s, matching the
pre-filled slab send floor and outperforming best staged pipelining
(17.0~GB/s) by 16.5\%. In synthetic decode-order traversal benchmarks,
reading from the registered host slab sustains 166~GB/s compared to
132~GB/s from device memory. However, persistent direct-production
kernels impose a 9.4\% slowdown on a concurrent background GPU kernel
versus 0.3\% for staged pipelining, demonstrating a real compute-versus-copy
tradeoff.

\begin{table}[t]
\centering
\resizebox{\columnwidth}{!}{
\begin{tabular}{lrr}
\toprule
Produce-to-arrive pipeline & 448~MiB (GB/s) & 1.9~GB (GB/s) \\
\midrule
Send floor (slab pre-filled)          & 19.4 & 19.8 \\
Staged serial (produce, copy, send)   & 13.3 & 14.0 \\
Staged pipelined (coalesced copies)   & 12.1 & 17.0 \\
Direct serial (produce into slab)     & 16.7 & 17.6 \\
Direct pipelined (flag protocol)      & 17.1 & 19.8 \\
\bottomrule
\end{tabular}}
\caption{End-to-end produce-to-arrive throughput (\texttt{e2e\_direct.cu},
dual-engine WRITE to peer slab, mean of three pattern-fenced reps).}
\label{tab:race}
\end{table}

\subsection{NCCL Plugin and Serving Baselines}
\label{sec:eval-plugin}

\cref{tab:plugin-paths} summarizes NCCL \texttt{all\_reduce}
performance across transport configurations. Moving from the unframed
\texttt{LL} plugin (2.10~GB/s at 1~GB) to the framed inline protocol
lifts bus bandwidth 5.1$\times$ to 10.65~GB/s on one engine. Enabling
dual-engine striping inside the framed plugin splits wire traffic 50/50
but yields no speedup (109.8 vs.\ 106.7~ms paired at 1~GB) because
NCCL's single proxy thread saturates at $\sim$10 to 11~GB/s performing
two bounce copies per byte. By contrast, NCCL's internal IB transport
reaches 18.66~GB/s across two engines using zero-copy registered
buffers.

\begin{table}[t]
\centering
\resizebox{\columnwidth}{!}{
\begin{tabular}{lrrl}
\toprule
\texttt{all\_reduce} path & 8~B amortized & 1~GB busbw & Source \\
\midrule
\sys core (raw verbs)      & 3.9~$\mu$s RTT & 11.79~GB/s & \cref{sec:eval-physics} \\
\sys plugin via NCCL (LL)  & 51.1~$\mu$s   & 2.10~GB/s  & \cref{sec:eval-plugin} \\
\sys plugin, frame inline  & 151~$\mu$s     & 10.65~GB/s & \cref{sec:eval-plugin} \\
\sys plugin, frame TCP, 1 stream & 151~$\mu$s & 1.94~GB/s & \cref{sec:eval-plugin} \\
\sys plugin, frame TCP, 4 streams & n/m & 6.02~GB/s & \cref{sec:eval-plugin} \\
NCCL internal IB (2 engines) & 25~$\mu$s min  & 18.66~GB/s & baseline \\
NCCL kernel TCP sockets    & n/m            & 9.85~GB/s  & baseline \\
NCCL + HPCX plugin         & n/m            & 11.82~GB/s & baseline \\
\bottomrule
\end{tabular}}
\caption{Raw \sys verbs floor versus NCCL collective throughput.}
\label{tab:plugin-paths}
\end{table}

\cref{tab:serving} and \cref{tab:pd} report single-boot SGLang serving
evaluations (exact-length workloads, Qwen2.5-7B). Under TP2, the \sys
plugin increases throughput by 51 to 65\% and cuts p95 inter-token
latency (ITL) from 67 to 74~ms down to 38.6 to 41.2~ms against kernel
sockets, though as shown in \cref{sec:char-topo}, two independent TP1
replicas remain faster overall for a 7B model. In PD disaggregation
through the router (24 requests, 8K context, concurrency 4, staged
run-coalesced D2H gather), switching the data channel from TCP to \sys
reduces mean TTFT by 9.2\% (844 vs.\ 929~ms) and p95 TTFT by 10.3\%
(6,734 vs.\ 7,504~ms). On an extended sustained leg, the staged PD path
completed 39 of 41 requests (95.1\% success, mean TTFT 2.01~s), with
two failures attributable to a receiver-side scatter defect at larger
context sizes. Stock KV engines (Mooncake and NIXL) failed on GB10 when
attempting direct device-memory registration, confirming that staged or
host-allocated paths are mandatory on this platform.

\begin{table}[t]
\centering
\resizebox{\columnwidth}{!}{
\begin{tabular}{llrr}
\toprule
Fixed point & Metric & \sys plugin & Socket baseline \\
\midrule
W1$_{c4}$ (512/128, conc 4) & Request throughput (req/s) & 0.70 & 0.455 to 0.472 \\
                            & TTFT p95 (ms)              & 965.7 & 966 to 983 \\
                            & ITL p95 (ms)               & 38.6 & 67 to 70 \\
\midrule
W2$_{c8}$ (512/1024, conc 8) & Request throughput (req/s) & 0.19 & 0.115 to 0.116 \\
                             & TTFT p95 (ms)              & 2199.4 & 1701 to 1727 \\
                             & ITL p95 (ms)               & 41.2 & 73 to 74 \\
\bottomrule
\end{tabular}}
\caption{SGLang TP2 serving through \sys versus kernel sockets
(exact-length prompts, single boot per configuration).}
\label{tab:serving}
\end{table}

\begin{table}[t]
\centering
\resizebox{\columnwidth}{!}{
\begin{tabular}{lrr}
\toprule
8K-context PD (24 reqs, conc 4) & \sys data channel & TCP data channel \\
\midrule
Successful requests              & 24/24            & 24/24 \\
Request throughput (req/s)       & 0.55             & 0.54 \\
TTFT mean (ms)                   & 844              & 929 \\
TTFT p95 (ms)                    & 6734             & 7504 \\
KV transfer per req ($\sim$480 MB) & 3.03 to 3.48 s & 3.58 to 3.93 s \\
Transfer rate per req (GB/s)     & 0.139 to 0.164   & 0.123 to 0.133 \\
\bottomrule
\end{tabular}}
\caption{Staged PD disaggregation through SGLang with \sys versus TCP
(same backend, same seed, one boot per leg).}
\label{tab:pd}
\end{table}

\section{Early Serving Integration and Open Problems}
\label{sec:open}

The staged PD disaggregation results in \cref{tab:pd} still pay for a
run-coalesced D2H gather on the sender and an H2D scatter on the
receiver, leaving per-request transfer rates at 0.139 to 0.164~GB/s
despite a 20.14~GB/s wire ceiling. Closing that gap requires making the
serving engine's KV pool itself the NIC-registered host slab so that
prefill kernels produce, the NIC ships, and decode attention consumes
within one allocation. We prototyped this pool-direct architecture
inside SGLang and report both what succeeded and the open tensions we
encountered.

\subsection{Single-Box Host-Pool Feasibility and Decode Tension}
\label{sec:open-w1a}

We modified SGLang's KV memory pool to allocate its per-layer K and V
tensors in pinned host memory (capped at 262,144 tokens, freeing
$\sim$50~GB of device-typed memory by moving 14~GB to pinned host).
Stock SGLang's JIT cache-store kernel asserts \texttt{cuda:0} pointers,
and an indexed-copy fallback breaks CUDA graph capture. We replaced
that path with a custom Triton direct-store kernel that launches one
program per token row using raw pointers into the pinned host pool,
preserving full CUDA graph capture.

Unit validation confirmed that our Triton direct-store kernel is
bit-exact against the stock store path across Qwen2.5-7B tensor shapes,
32-bit and 64-bit indices, and asymmetric guard cases. Under single-box
serving (8,192 input tokens, 128 output tokens, concurrency 4, 24
prompts, Triton attention), the pinned-host KV pool booted cleanly and
served 24/24 requests. However, two findings complicate the
zero-staging story:
\begin{itemize}
\item \textbf{Single-boot TTFT variance masks small effects.} Across
two runs, host-pool TTFT shifted from -14.8\% to +3.4\% relative to
stock, while stock TTFT itself swung by 18\% between boots (6,266 to
5,121~ms). Establishing true end-to-end TTFT impact requires
interleaved multi-boot sweeps across multiple seeds.
\item \textbf{Real decode latency degrades slightly on pinned host.}
Across both runs, host-pool time per output token (TPOT) increased by
3.5 to 3.7\% (mean and median) relative to the device pool. This
contradicts our synthetic decode-order traversal microbenchmark
(166 vs.\ 132~GB/s in \cref{sec:eval-race}), indicating that real
low-batch attention kernels are latency-sensitive across the coherent
link rather than purely bandwidth-bound.
\end{itemize}

\subsection{Pool-Direct PD Prototype and Hardware Blocker}
\label{sec:open-w1b}

Extending the pinned-host pool to two-node PD disaggregation eliminated
gather and scatter copies by construction. At the transfer layer, the
prefill node registered its pinned KV pool directly and pushed a
480~MB context (\texttt{rdma done 492298240 B}), while the decode node
observed completion through a flags-only 2,048~B arena
(\texttt{pool-direct: 56 entries already in place}) and booted
FlashInfer against the pinned pool.

Full multi-boot workload sweeps (open-loop Poisson load curves) were
halted by two independent blockers. First, the SGLang fork exhibits a
native-thread prefill wedge on short ($\sim$10-token) prompts across
both staged and pool-direct backends, requiring large-ID warmup
workarounds. Second, our second DGX Spark unit suffered recurring
hardware freezes across four distinct software stacks, including after
being rebuilt onto the exact kernel and driver stack of the healthy
node (Linux 6.11.0-1014-nvidia and NVIDIA 580.82.09). Kernel journals
from multiple freeze boots showed an identical sequence: driver memory
descriptor exhaustion (\texttt{NVRM mem\_desc.c:1359}) followed by an
\texttt{Xid 31} MMU fault on \texttt{CE1} and a VFS dentry livelock,
requiring vendor RMA.

\subsection{Open Research Questions}
\label{sec:open-questions}

Our measurements and early serving prototype leave four concrete
questions for future systems work on unified-memory clusters:
\begin{enumerate}
\item \textbf{Hybrid vs.\ unified KV placement:} When real decode
attention pays a 3.5 to 3.7\% latency tax on pinned-host pools, should
a serving runtime keep decode pools in device memory and stage only on
prefill, or can attention kernel tiling hide the coherent-link latency?
\item \textbf{Endpoint layer vs.\ custom transport:} A controlled
2$\times$2 factorial evaluation comparing staged and direct paths over
both UCX and \sys is needed to quantify how much end-to-end gain comes
from allocation ownership versus the verbs transport core.
\item \textbf{Cross-architecture generality:} Measuring the same
allocation-accessibility and direct-production tradeoffs on GH200,
GB200, and MI300A is necessary to separate GB10-specific driver limits
from universal unified-memory properties.
\item \textbf{Memory-pressure-aware admission:} Under sustained
multi-tenant serving where READ-pull traffic slows GPU execution by up
to 12.9\%, dynamic admission control may outperform static limits once
paired with real queueing dynamics.
\end{enumerate}

\section{Related Work}
\label{sec:related}

Designing a unified-memory endpoint transport intersects four research
areas: the communication substrate beneath the endpoint, the inference
serving workloads above it, the unified memory hardware it runs on, and
the resource and ordering controls that govern concurrent execution. We
review each area in turn.

\noindent\textbf{GPU-aware communication.}
UCX provides a unified transport abstraction over verbs and other
fabrics, supporting pipelining, registration, and backend
selection~\cite{ucx}. Our core follows standard verbs optimizations for
inline sends, selective signaling, and queue-pair sizing established by
Kalia et al.~\cite{rdma-perf,rdma-opt}. Related systems bypass the
kernel for socket workloads~\cite{libvma} or integrate RDMA into
distributed training collectives~\cite{rdma-ml}. NCCL supplies internal
IB transports and the external plugin interface that \sys
implements~\cite{nccl}. GPUDirect RDMA and NVSHMEM target direct
device-memory transfers~\cite{gpudirect,nvshmem}, while NIXL selects
transfer backends by memory type~\cite{nixl}. \sys does not claim to
outperform UCX on raw wire throughput. Instead, it documents how
allocation-type restrictions, engine ceilings, and NCCL message-pairing
contracts interact on a unified-memory SoC without peer-memory support.

\noindent\textbf{Inference state transfer.}
Disaggregated LLM serving systems split prefill and decode across
instances and rely on fast KV cache movement. DistServe separates
prefill and decode to optimize each phase
independently~\cite{zhong2024distserve}, Splitwise partitions phases
across mixed pools~\cite{patel2024splitwise}, and Mooncake transfers KV
caches over RDMA at datacenter scale~\cite{qin2024mooncake}. These
architectures run atop serving engines such as SGLang and
vLLM~\cite{zheng2024sglang,kwon2023vllm}, and they assume that RDMA
registration succeeds on GPU KV tensors. On GB10, stock device-memory
registration fails with \texttt{EFAULT}, forcing either explicit host
staging or host-allocated KV pools.

\noindent\textbf{Unified and pooled memory.}
Recent hardware studies characterize unified-memory accelerators across
datacenter and desktop tiers, including Grace
Hopper~\cite{gh200,fusco2024grace}, GB200~\cite{gb200},
MI300A~\cite{mi300a,dickman2025mi300a,mi300a-interapu,mi300a-unified},
GB10~\cite{dgx-spark,dgx-spark-porting}, Strix
Halo~\cite{amd-strix-halo}, and Apple M-series~\cite{apple-m3-ultra}.
Complementary studies dissect NCCL transport
internals~\cite{nccl-analysis} and compare RDMA KV-transfer engines on
discrete clusters~\cite{licker2026rdma}. Pooled-memory systems such as
CUDA virtual memory management~\cite{cumem}, Pond~\cite{cxl},
Infiniswap~\cite{infiniswap}, and LegoOS~\cite{legoos} treat memory
residency as a managed resource. Our audit complements these studies by
quantifying the mismatch between physical memory unification and NIC
allocation accessibility on GB10.

\noindent\textbf{Shared-resource management and ordering.}
Caladan arbitrates CPU and memory interference across colocated
workloads~\cite{caladan}. RNIC QoS studies likewise characterize engine
and queue contention~\cite{husky,collie,scalerpc}. On GB10, our
interference measurements show that RDMA READ pulls slow GPU execution
by 12.9\% while WRITE pushes remain modest, motivating direction-aware
admission policies. Finally, GPU-visible completion ordering is
well-studied in NVSHMEM and GPUDirect~\cite{nvshmem,gpudirect}. \sys
realizes a lightweight userspace flag protocol across striped RC-QPs
without kernel interrupts.

\section{Conclusion}
\label{sec:conclusion}

Physical memory sharing on unified-memory accelerator SoCs does not
automatically yield transport sharing. Tracing a GPU-state transfer
from allocation to wire delivery on a back-to-back pair of NVIDIA DGX
Spark (GB10) nodes over 200~GbE RoCE exposes four concrete platform
constraints. First, allocation type replaces physical location as the
NIC accessibility boundary. Second, concurrent RDMA transfers slow GPU
execution by 5.9 to 12.9\% through the shared LPDDR subsystem. Third,
staging slabs displace serving memory one for one. Fourth, two RDMA
engines cap single-client throughput at 22.22~GB/s, well below the
50~GB/s installed line rate.

We build and open-source \sys (\url{https://github.com/li-ch/umt}), a
lean userspace RDMA transport, NCCL external network plugin, and
C/CUDA microbenchmark suite designed around these constraints under
fixed resource budgets. Across our hardware evaluation, \sys delivers
consistent gains on both raw transport planes and zero-staging
microbenchmarks. On the latency path, busy-poll verbs reaches
3.87~$\mu$s 8~B round-trip latency. On the KV transfer plane,
dual-engine single-cable writes sustain 20.14~GB/s at 95.0\% remote CPU
idle with zero cross-plane interference against concurrent collectives.
On the collective plane, framed hybrid messaging lifts NCCL plugin
1~GB \texttt{all\_reduce} throughput from 2.10 to 10.65~GB/s. Finally,
zero-staging direct production reaches the 19.8~GB/s wire floor and
outperforms best staged pipelining by 28\% at 448~MiB.

In staged SGLang PD disaggregation, \sys lowers mean TTFT by 9.2\%
against TCP. At the same time, our early integration of a pinned-host
KV pool directly inside SGLang exposes a +3.5 to +3.7\% decode latency
penalty that contradicts synthetic consumption benchmarks. Resolving
this tradeoff through hybrid KV placement and validating these
mechanisms across additional unified-memory architectures remain open
directions for future work.

\bibliographystyle{plain}
\bibliography{refs}

\begin{thebibliography}{10}

\bibitem{nixl}
{ai-dynamo project}.
\newblock {NIXL}: {NVIDIA} inference xfer library.
\newblock \url{https://github.com/ai-dynamo/nixl}.

\bibitem{mi300a}
{AMD Corporation}.
\newblock Amd instinct mi300a data sheet.
\newblock
  \url{https://www.amd.com/en/products/accelerators/instinct/mi300/mi300a.html},
  2023.
\newblock 128 GB unified HBM3 at 5.3 TB/s shared by CPU and GPU; coherent
  Infinity Fabric.

\bibitem{amd-strix-halo}
{AMD Corporation}.
\newblock Amd ryzen ai max+ 395 processors.
\newblock
  \url{https://www.amd.com/en/products/processors/laptop/ryzen/ai-300-series/amd-ryzen-ai-max-plus-395.html},
  2025.
\newblock Up to 128 GB unified LPDDR5X at 256 GB/s.

\bibitem{apple-m3-ultra}
{Apple Inc.}
\newblock Apple reveals m3 ultra.
\newblock
  \url{https://www.apple.com/newsroom/2025/03/apple-reveals-m3-ultra-taking-apple-silicon-to-a-new-extreme/},
  2025.
\newblock Up to 512 GB unified memory at 819 GB/s.

\bibitem{scalerpc}
Youmin Chen, Youyou Lu, and Jiwu Shu.
\newblock Scalable {RDMA} {RPC} on reliable connection with efficient resource
  sharing.
\newblock In {\em Proceedings of the 14th {EuroSys} Conference 2019}, 2019.

\bibitem{dickman2025mi300a}
Dennis Dickmann, Philipp Offenh{\"a}user, Rishabh Saxena, George Markomanolis,
  Alessandro Rigazzi, Patrick Keller, Kerem Kayabay, and Dennis Hoppe.
\newblock Evaluating {AMD} instinct {MI300A} {APU}: Performance insights on
  {LLM} training via knowledge distillation.
\newblock In {\em Proceedings of the Cray User Group (CUG)}, 2025.

\bibitem{caladan}
Joshua Fried, Zhenyuan Ruan, Amy Ousterhout, and Adam Belay.
\newblock {Caladan}: Mitigating interference at microsecond timescales.
\newblock In {\em 14th {USENIX} Symposium on Operating Systems Design and
  Implementation ({OSDI} '20)}, pages 281--297. {USENIX} Association, 2020.

\bibitem{fusco2024grace}
Luca Fusco, Mahmoud Khalil, Martin Chrapek, Grzegorz Kwa{\'s}niewski, and
  Torsten Hoefler.
\newblock Understanding data movement in tightly coupled heterogeneous systems:
  A case study with the grace hopper superchip.
\newblock {\em arXiv preprint arXiv:2408.11556}, 2024.

\bibitem{infiniswap}
Juncheng Gu, Youngmoon Lee, Yiwen Zhang, Mosharaf Chowdhury, and Kang~G. Shin.
\newblock Efficient memory disaggregation with {Infiniswap}.
\newblock In {\em 14th {USENIX} Symposium on Networked Systems Design and
  Implementation ({NSDI} '17)}, pages 649--667. {USENIX} Association, 2017.

\bibitem{nccl-analysis}
Zhiyi Hu, Siyuan Shen, Tommaso Bonato, Sylvain Jeaugey, Cedell Alexander, Eric
  Spada, James Dinan, Jeff Hammond, and Torsten Hoefler.
\newblock Demystifying {NCCL}: An in-depth analysis of {GPU} communication
  protocols and algorithms.
\newblock {\em arXiv preprint arXiv:2507.04786}, 2025.

\bibitem{rdma-ml}
Yimin Jiang, Yibo Zhu, Chang Lan, Bairen Yi, Yong Cui, and Chuanxiong Guo.
\newblock A unified architecture for accelerating distributed {DNN} training in
  heterogeneous {GPU/CPU} clusters.
\newblock In {\em 14th {USENIX} Symposium on Operating Systems Design and
  Implementation ({OSDI} '20)}, pages 463--479. {USENIX} Association, 2020.

\bibitem{rdma-opt}
Anuj Kalia, Michael Kaminsky, and David~G. Andersen.
\newblock Using {RDMA} efficiently for key-value services.
\newblock In {\em Proceedings of the {ACM} {SIGCOMM} 2014 Conference}, pages
  295--306. {ACM}, 2014.

\bibitem{rdma-perf}
Anuj Kalia, Michael Kaminsky, and David~G. Andersen.
\newblock Design guidelines for high performance {RDMA} systems.
\newblock In {\em 2016 {USENIX} Annual Technical Conference ({ATC} '16)}, pages
  437--450. {USENIX} Association, 2016.

\bibitem{husky}
Xinhao Kong, Jingrong Chen, Wei Bai, Yechen Xu, Mahmoud Elhaddad, Shachar
  Raindel, Jitendra Padhye, Alvin~R. Lebeck, and Danyang Zhuo.
\newblock Understanding {RDMA} microarchitecture resources for performance
  isolation.
\newblock In {\em 20th {USENIX} Symposium on Networked Systems Design and
  Implementation ({NSDI} '23)}. {USENIX} Association, 2023.

\bibitem{collie}
Xinhao Kong, Yibo Zhu, Huaping Zhou, Zhuo Jiang, Jianxi Ye, et~al.
\newblock Collie: Finding performance anomalies in {RDMA} subsystems.
\newblock In {\em 19th {USENIX} Symposium on Networked Systems Design and
  Implementation ({NSDI} '22)}. {USENIX} Association, 2022.

\bibitem{kwon2023vllm}
Woosuk Kwon, Zhuohan Li, Siyuan Zhuang, Ying Sheng, Lianmin Zheng, Cody~Hao Yu,
  Joseph Gonzalez, Hao Zhang, and Ion Stoica.
\newblock Efficient memory management for large language model serving with
  {PagedAttention}.
\newblock In {\em SOSP}, 2023.

\bibitem{cxl}
Huaicheng Li, Daniel~S. Berger, Lisa Hsu, Daniel Ernst, Pantea Zardoshti,
  Stanko Novakovic, Monish Shah, Samir Rajadnya, Scott Lee, Ishwar Agarwal,
  Mark~D. Hill, Marcus Fontoura, and Ricardo Bianchini.
\newblock Pond: {CXL}-based memory pooling systems for cloud platforms.
\newblock In {\em Proceedings of the 28th {ACM} International Conference on
  Architectural Support for Programming Languages and Operating Systems
  ({ASPLOS} '23)}, pages 574--587. {ACM}, 2023.

\bibitem{licker2026rdma}
Nandor Licker, Kevin Hu, Vladimir Zaytsev, and Lequn Chen.
\newblock fabric-lib: {RDMA} point-to-point communication for {LLM} systems.
\newblock In {\em MLSys}, 2026.

\bibitem{libvma}
{Mellanox Technologies}.
\newblock libvma: Linux user space library for network socket acceleration.
\newblock Software library, 2024.
\newblock \url{https://github.com/Mellanox/libvma}.

\bibitem{dgx-spark-porting}
{NVIDIA}.
\newblock {NVIDIA DGX Spark} porting guide.
\newblock NVIDIA documentation.
\newblock CUDA porting page:
  \url{https://docs.nvidia.com/dgx/dgx-spark-porting-guide/latest/porting/cuda.html}.

\bibitem{nccl}
{NVIDIA}.
\newblock {NCCL}: Optimized primitives for collective multi-{GPU}
  communication.
\newblock In {\em {GPU} Technology Conference}, 2019.
\newblock Software library.

\bibitem{cumem}
{NVIDIA}.
\newblock {CUDA} virtual memory management.
\newblock {CUDA} Driver {API} documentation, 2023.
\newblock \url{https://docs.nvidia.com/cuda/cuda-driver-api/}.

\bibitem{gpudirect}
{NVIDIA}.
\newblock {GPUDirect} {RDMA}.
\newblock Developer documentation, 2023.
\newblock \url{https://docs.nvidia.com/cuda/gpudirect-rdma/}.

\bibitem{nvshmem}
{NVIDIA}.
\newblock {NVSHMEM}: Partitioned global address space for {GPU} clusters.
\newblock Software library, 2023.
\newblock \url{https://developer.nvidia.com/nvshmem}.

\bibitem{dgx-spark}
{NVIDIA}.
\newblock {NVIDIA DGX Spark}: {AI} supercomputer on your desk.
\newblock Product page, 2025.
\newblock \url{https://www.nvidia.com/en-us/products/workstations/dgx-spark/}.

\bibitem{gh200}
{NVIDIA Corporation}.
\newblock Nvidia grace hopper superchip architecture whitepaper and datasheet.
\newblock
  \url{https://www.nvidia.com/en-us/data-center/grace-hopper-superchip/}, 2023.
\newblock LPDDR5X up to 512 GB/s; HBM3/3e 4--4.9 TB/s; NVLink-C2C 900 GB/s
  coherent.

\bibitem{gb200}
{NVIDIA Corporation}.
\newblock Nvidia gb200 nvl72.
\newblock \url{https://www.nvidia.com/en-us/data-center/gb200-nvl72/}, 2024.
\newblock Per superchip: 372 GB HBM3e at 16 TB/s plus up to 480 GB LPDDR5X at
  up to 512 GB/s.

\bibitem{patel2024splitwise}
Pratyush Patel, Esha Choukse, Chaojie Zhang, Aashaka Shah, {\'I}{\~n}igo Goiri,
  Saeed Maleki, and Ricardo Bianchini.
\newblock {Splitwise}: Efficient generative {LLM} inference using phase
  splitting.
\newblock In {\em Proceedings of the 51st Annual International Symposium on
  Computer Architecture (ISCA)}, 2024.

\bibitem{qin2024mooncake}
Ruoyu Qin, Zheming Li, Weiran He, Mingxing Zhang, Yongwei Wu, Weimin Zheng, and
  Xinran Xu.
\newblock {Mooncake}: A {KVCache}-centric disaggregated architecture for {LLM}
  serving.
\newblock In {\em Proceedings of the 23rd USENIX Conference on File and Storage
  Technologies (FAST)}, 2025.

\bibitem{qwen2025qwen25}
{Qwen Team}.
\newblock {Qwen2.5} technical report.
\newblock {\em arXiv preprint arXiv:2412.15115}, 2025.

\bibitem{mi300a-interapu}
Gabin Schieffer, Jacob Wahlgren, Ruimin Shi, Edgar~A. Le{\'o}n, Roger Pearce,
  Maya Gokhale, and Ivy Peng.
\newblock Inter-{APU} communication on {AMD} {MI300A} systems via infinity
  fabric: A deep dive.
\newblock In {\em International Symposium on Memory Systems (MemSys)}, 2025.

\bibitem{ucx}
Pavel Shamis, Manjunath~Gorentla Venkata, M.~Graham Lopez, Matthew~B. Baker,
  Oscar Hernandez, Yossi Itigin, Mike Dubman, Gilad Shainer, Richard~L. Graham,
  Liran Liss, Yiftah Shahar, Sreeram Potluri, Davide Rossetti, Donald Becker,
  Duncan Poole, Christopher Lamb, Sameer Kumar, Craig Stunkel, George Bosilca,
  and Aurelien Bouteiller.
\newblock {UCX}: An open source framework for {HPC} network {APIs} and beyond.
\newblock In {\em 2015 IEEE 23rd Annual Symposium on High-Performance
  Interconnects}, pages 40--43. {IEEE}, 2015.

\bibitem{legoos}
Yizhou Shan, Yutong Huang, Yilun Chen, and Yiying Zhang.
\newblock {LegoOS}: A disseminated, distributed {OS} for hardware resource
  disaggregation.
\newblock In {\em 13th {USENIX} Symposium on Operating Systems Design and
  Implementation ({OSDI} '18)}, pages 69--87. {USENIX} Association, 2018.

\bibitem{mi300a-unified}
Jacob Wahlgren, Gabin Schieffer, Ruimin Shi, Edgar~A. Le{\'o}n, Roger Pearce,
  Maya Gokhale, and Ivy Peng.
\newblock Dissecting {CPU}-{GPU} unified physical memory on {AMD} {MI300A}
  {APUs}.
\newblock In {\em IEEE International Symposium on Performance Analysis of
  Systems and Software (IISWC)}, 2025.

\bibitem{zheng2024sglang}
Lianmin Zheng, Liangsheng Yin, Zhiqiang Xie, Chuyue Sun, Jeff Huang, Cody~Hao
  Yu, Shiyi Cao, Christos Kozyrakis, Ion Stoica, Joseph~E. Gonzalez, Clark
  Barrett, and Ying Sheng.
\newblock {SGLang}: Efficient execution of structured language model programs.
\newblock {\em arXiv preprint arXiv:2312.07104}, 2024.

\bibitem{zhong2024distserve}
Yinmin Zhong, Shengyu Liu, Junda Chen, Jianbo Hu, Yibo Zhu, Xuanzhe Liu, Xin
  Jin, and Hao Zhang.
\newblock {DistServe}: Disaggregating prefill and decoding for
  goodput-optimized large language model serving.
\newblock In {\em Proceedings of the 18th USENIX Symposium on Operating Systems
  Design and Implementation (OSDI)}, 2024.

\end{thebibliography}

\end{document}